\documentclass[conference,onecolumn,11pt]{IEEEtran}
\IEEEoverridecommandlockouts
\usepackage{cite}
\usepackage{amsmath,amssymb,amsfonts}
\usepackage{algorithmic}
\usepackage{graphicx}
\usepackage{textcomp}
\usepackage{xcolor}
\usepackage{booktabs}
\usepackage{url}
\usepackage[normalem]{ulem}
\usepackage{subcaption}
\usepackage{placeins}

\newif\ifshowedits \showeditstrue
\newif\ifaccept \acceptfalse
\ifdefined\ARXIV \showeditsfalse \fi
\ifshowedits
  \newcommand{\todo}[1]{{\color{red}\textbf{[TODO:} #1\textbf{]}}}

  \newcommand{\note}[1]{\,{\color{gray}\footnotesize(#1)}}
\else
  \newcommand{\todo}[1]{}

  \newcommand{\note}[1]{}
\fi

\begin{document}

\title{Voice Call Capacity of LEO NR-NTN: Impact of Robust Header Compression and Semi-Persistent Scheduling
}

\author{\IEEEauthorblockN{Ashkan Moharrami}
\IEEEauthorblockA{\textit{Department of Systems and Computer Engineering} \\
\textit{Carleton University}\\
Ottawa, Ontario, Canada \\
AshkanMoharrami@cunet.carleton.ca}
\and
\IEEEauthorblockN{Halim Yanikomeroglu}
\IEEEauthorblockA{\textit{Department of Systems and Computer Engineering} \\
\textit{Carleton University}\\
Ottawa, Ontario, Canada \\
Halim.Yanikomeroglu@sce.carleton.ca}
}

\maketitle

\begin{abstract}
Although Non-Terrestrial Networks (NTN) are expected to provide extensive coverage and attract millions of mobile subscribers in the coming years, many challenges remain to be overcome. Due to the large distance and delay, handheld User Equipment (UE) with its limited transmit power and antenna gain struggles to stay connected even for low-bitrate applications such as voice calls. Several new approaches have been proposed to adapt voice codecs to these limitations. There are also well-known techniques that have long been used in cellular networks to facilitate voice calls. Robust Header Compression (RoHC) and Semi-Persistent Scheduling (SPS) were successfully integrated into 4G LTE and 5G NR to accommodate VoIP services with higher quality and reliability. Whether, and to what extent, these solutions benefit LEO networks remains an open question. In this paper, we estimate the capacity of an NR-LEO satellite for simultaneous direct-to-cell voice calls. We calculate the maximum number of simultaneous calls that such a network can support within the latency and packet error rate bounds of 5QI~1 and demonstrate how RoHC and SPS improve that number. Our results show that in a low-bandwidth NR cell dynamic scheduling is PDCCH-limited and therefore SPS can more than double the capacity of a 5-MHz beam for simultaneous calls. Although due to the unfavorable uplink link budget, a handheld can barely meet the quality criteria without RoHC, our results show that a constant header RoHC scheme can increase the capacity by up to 47\%.
\end{abstract}


\section{Introduction}
LEO satellites are expected to become a major part of mobile communications and integrate with terrestrial networks to provide more coverage and reliability worldwide within the next decade. Satellite connectivity for handheld mobile devices has already been demonstrated for low-demand applications~\cite{tmobile_tsat} but successful deployment of more demanding services depends on overcoming challenges such as latency, error and low bit-rate. Depending on the application, these drawbacks can be far more severe; e.g., voice calls require low throughput but are sensitive to latency and jitter. Several techniques and adjustments have been proposed to increase the reliability of NR-NTN voice calls~\cite{hellstrom2026,liu2025vontn}. Studies have highlighted that reducing traffic overhead is essential for realizing voice calls in NTN~\cite{tr26940,tr23700_19}. Robust Header Compression (RoHC)~\cite{rfc3095} is a versatile technique to compress packet headers and has been widely implemented to improve quality and resilience for VoLTE and VoNR services~\cite{gsma_ir92,gsma_ng114}. Similarly, thanks to the repetitive pattern and small size of voice packets, the Semi-Persistent Scheduling (SPS) technique has reduced the control signaling on the PDCCH for voice calls and further increased the capacity of the network~\cite{ts38321,r1_nbiot_sps,r1_qc_sps}. Since NR-NTN links are power-limited and error-prone, the effect of these two techniques on capacity and QoS for voice calls is of interest. In this work, we use ns-3 to model voice calls in a LEO satellite network and quantify how much these two techniques improve capacity.

\subsection{Contribution}
In this work, we expand on ns-3-NTN v1.1.0 (ns-3.48)~\cite{ns3ntn} to add new features and simulate a simultaneous voice call scenario on NR-NTN for a single-beam LEO satellite with RoHC and SPS to find an upper bound for system performance and capacity with these techniques compared to legacy dynamic scheduling. For this purpose, ns-3 modules were modified to support realistic DCI-level PDCCH modelling and features like PUSCH repetition, all based on the 3GPP NR specifications~\cite{ts38212,ts38213}. Two RoHC and one SPS scheme were considered and combined to match the NR-NTN framework, for two codecs: AMR-NB at 4.75~kb/s with 20-ms frames and an ultra-low-bit-rate codec (ULBC) \cite{ulbc} with 80-ms frames. These are the main observations and conclusions:\\
1) The low-bandwidth NR cell is PDCCH-bounded under dynamic scheduling.\\
2) SPS increases the system capacity by a factor of 2.3 to 2.8.\\
3) RoHC is essential for realizing voice calls, and the constant scheme outperforms the variable scheme by up to 12.4\% with AMR-NB and up to 46.8\% with ULBC.\\
4) Even at low load, constant RoHC lowers the 98th-percentile uplink delay by 5 to 10~ms.

\section{System Model and Simulator}\label{sec:model}
\subsection{Scenarios}
\begin{figure}[!t]
\centering
\includegraphics[width=\textwidth]{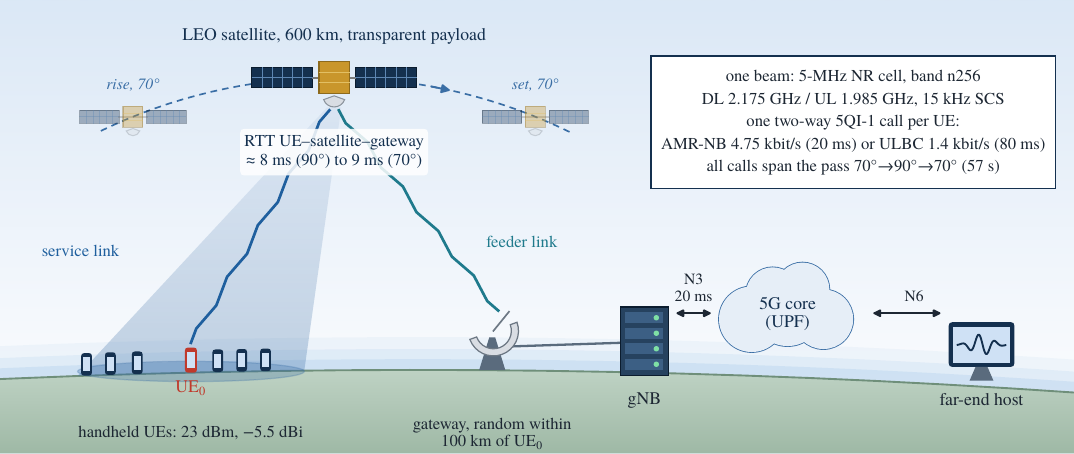}
\caption{Simulated scenario: handheld UEs under one beam of a transparent LEO satellite at 600~km, a gateway within 100~km of UE$_0$, and the gNB, 5G core and far-end host on the ground.}
\label{fig:scenario}
\end{figure}

We consider a transparent LEO satellite at 600~km serving handheld UEs in S-band with the parameters of TR~38.821 SC~9~\cite{tr38821} (Fig.~\ref{fig:scenario} and Table~\ref{tab:params}). The satellite is connected to the 5G Core through a gateway, where the gNB is located (feeder link), and there is a fixed one-way delay of 20~ms between the gNB and the UPF. The UEs are randomly distributed in the beam with UE$_0$ at the center and the feeder link gateway is randomly located within 100~km of UE$_0$. Each UE holds a voice call with a far-end host at the other side of the core with 5QI~1 bearer requirements. All calls run for a partial pass, from $70^\circ$ elevation through zenith back to $70^\circ$ (57~s) and they start and finish with UE$_0$'s call. The beam carrier is a 5-MHz NR cell in band n256 with center frequency of 2.175~GHz in downlink and 1.985~GHz in uplink. The users are assumed to be in LOS conditions throughout the pass but gain, fading and loss parameters are selected conservatively: UE gain is $-5.5$~dBi, and shadowing and scintillation losses are fixed throughout the pass like SC~9. After the pass, key performance indicators (KPI) for delay, PER and channel utilization are averaged over the runs and depicted on plots per number of users and scenario.

\begin{table}[!t]
\caption{Simulation parameters}\label{tab:params}
\centering
\footnotesize
\begin{tabular}{@{}ll@{}}
\toprule
Parameter & Value \\
\midrule
Orbit, altitude & LEO, 600~km, transparent payload \\
Satellite parameters & TR~38.821 Set-1 \\
Band, carrier, bandwidth & S-band, n256, 2.175~GHz DL / 1.985~GHz UL, 5~MHz (25~RB) \\
Numerology & 15~kHz SCS, 1~ms slot \\
Beams & 1 \\
UE & handheld, 23~dBm, $-5.5$~dBi antenna \\
Channel & TR~38.811 NTN-TDL-C, 1.14~km/h \\
Loss & TR~38.821 SC~9, LOS (no clutter loss), 3~dB shadowing, 2.2~dB scintillation, 0.1~dB gases \\
Elevation & 70--90--70$^\circ$ (57~s) \\
Ground delay & gNB--UPF 20~ms (fixed)\\
CORESET & 24~RB $\times$ 3 symbols, 12~CCEs \\
$K_\mathrm{offset}$ & cell-level, broadcast, max 9 slots \\
PUSCH repetitions & auto, Rel-17 set \{1,\dots,32\} \\
Data error model & NrEesmIrT1, BLER target 10\% \\
Control error model & DCI 0\_0 and 1\_0 (37-bit), BLER target 1\% \\
Scheduler & proportional fair, repetition-aware \\
DL power & up to 6~dB boost per RB, PFD limit $-90$~dBm/MHz\\
Codec & AMR-NB 4.75~kb/s, 20~ms; ULBC 1.4~kb/s, 80~ms \\
Payload size & voice: 14~B, SID: 7~B (both codecs) \\
Voice model & NGMN VoIP, VAF $\sim N(0.5, 0.05)$, mean talk spurt 1~s \\
RoHC & RFC~3095 profile~1, O-mode \\
RoHC header & constant: 3~B; variable: UO-0 3~B, UOR-2-EXT-3 13~B, UOR-2 5~B, IR 39~B \\
PDCP/RLC/MAC header & 2~B / 1~B / 2~B \\
UDP checksum & on in the variable case, 2~B; off in the constant case \\
HARQ & on, max.\ retransmissions: 3, processes: 16\\
SPS/CG period & 20 or 80~ms (talk), 160~ms (silence) \\
Discard timer & 100~ms, gNB and UE \\
Run length, seeds & one pass (57~s), 5 runs \\
\bottomrule
\end{tabular}
\end{table}

\subsection{Voice traffic, overhead and RoHC}
There are two codec schemes: AMR-NB 4.75~kb/s (20-ms frames) and ULBC 1.4~kb/s (80-ms frames). Each call carries the frames with hangover and discontinuous transmission: a SID\_FIRST frame starts each silence period, the first SID\_UPDATE follows 60~ms later (80~ms with ULBC), and then one every 160~ms. Talk spurts and silence follow the NGMN VoIP model with a random voice activity factor of $N(0.5, 0.05)$ and a mean talk spurt duration of 1~second. Each voice or SID frame of $P$ bytes makes a packet of
\begin{equation}
B = P + H_\mathrm{IP} + H_\mathrm{L2}, \label{eq:tbs}
\end{equation}
where $H_\mathrm{IP}$ is the IP/UDP/RTP header (40~B) and $H_\mathrm{L2}$ the NR PDCP, RLC and MAC headers. For both codecs, $P=14$~B for voice and 7~B for SID, and $H_\mathrm{L2}=5$~B (PDCP 2, RLC 1, MAC subheader 2). Without RoHC, a downlink voice/SID packet is 59/52~B respectively. In the uplink, a block that carries a buffer status report (BSR) adds 2~B (short BSR), i.e., 61/54~B.

\begin{figure}[!t]
\centering
\begin{subfigure}[t]{0.32\linewidth}
  \centering
  \includegraphics[width=\linewidth]{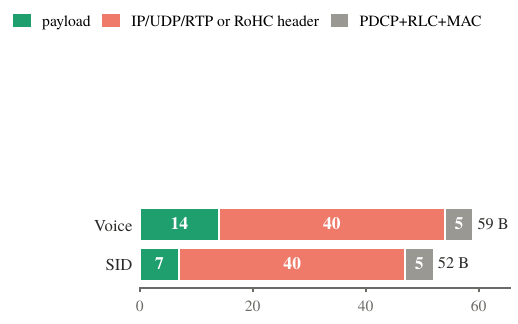}
  \caption{RoHC off}
  \label{fig:pktA}
\end{subfigure}\hfill
\begin{subfigure}[t]{0.32\linewidth}
  \centering
  \includegraphics[width=\linewidth]{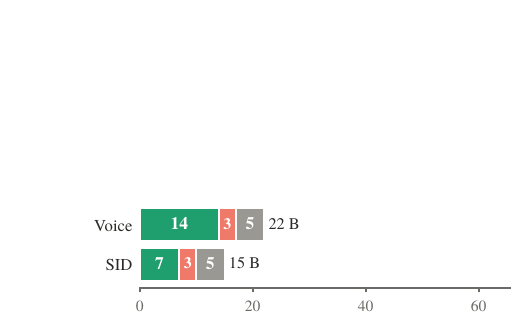}
  \caption{Constant RoHC}
  \label{fig:pktB}
\end{subfigure}\hfill
\begin{subfigure}[t]{0.32\linewidth}
  \centering
  \includegraphics[width=\linewidth]{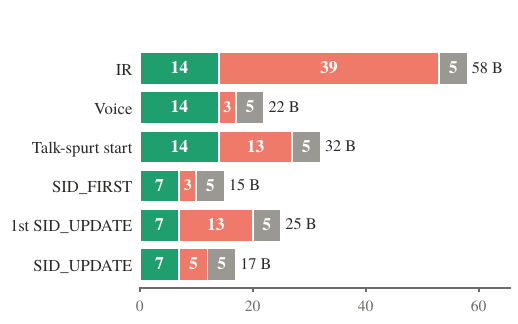}
  \caption{Variable RoHC}
  \label{fig:pktC}
\end{subfigure}
\caption{Packet types and sizes for the RoHC schemes.}
\label{fig:pkttypes}
\end{figure}

RoHC (RFC~3095 profile~1, RTP/UDP/IP) runs in bidirectional optimistic (O) mode in the PDCP of the UE and the gNB~\cite{rfc3095}. Two schemes are considered for headers: 1)~constant RoHC, and 2)~variable RoHC. The former is a special case where all headers are compressed to 3~bytes (UOR-2 with no UDP checksum) even at initialization, as assumed in TR~26.940~\cite{tr26940}; it resembles a compressor with a static context, such as CRTP~\cite{qualSa}. The latter starts with uncompressed initialization and refresh (IR) packets and there are three header types in the steady state: the first four packets of a talk spurt and the first four SID update packets carry a 13-byte UOR-2-EXT-3 header, later SID updates a 5-byte UOR-2 header, and all other headers are regular 3-byte UO-0 ({Fig.~\ref{fig:pkttypes}}).

Without RoHC, the system barely has any voice capacity: the voice block is at least 59~B, and with one RB in uplink, the UE needs about MCS~21 (64QAM) and many repetitions to send the packet. Even with a single call in the beam, a large share of the uplink packets is expected to exceed the 100-ms budget, far beyond the 2\% that 5QI~1 allows. Therefore, scenarios with RoHC off are skipped.

\subsection{Scheduling schemes}
Two scheduling techniques are considered: 1)~dynamic and 2)~SPS. With dynamic scheduling, each active call needs one downlink assignment per downlink packet and one uplink grant per uplink packet. We use SPS as a general term for scheduling without a DCI per packet in both directions: downlink SPS (DL~SPS) and uplink configured grant Type~2 (CG) of TS~38.321~\cite{ts38321}. Both are activated and released by a DCI. In SPS, each call has two configurations in each direction: a talk configuration with a period of 20 or 80~ms, depending on the codec, and a silence configuration with a period of 160~ms. At every change between talk and silence, the active configuration is released and the other one activated, which takes two DCIs.

In all scenarios, retransmissions require a DCI. The SPS scheme re-activates the configuration with a new MCS or number of repetitions when link adaptation is required. The release of a downlink SPS configuration is confirmed by the UE with a HARQ-ACK~\cite{ts38213} and the activation and release of an uplink CG are confirmed with a MAC CE. Since the UE has to acknowledge two configurations at once, it needs to send a 6-byte Multiple Entry configured grant confirmation. 
The two scheduling schemes are combined with the two RoHC options and make four scenarios, A to D (Table~\ref{tab:cases}).

\begin{figure}[!t]
\centering
\includegraphics[width=\linewidth]{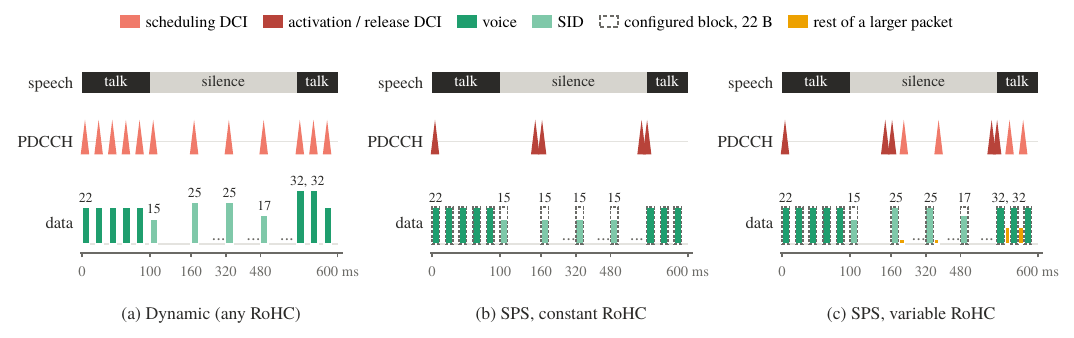}
\caption{PDCCH and data of one call under each scheduling scheme.} 
\label{fig:schemes}
\end{figure}

\begin{table}[!h]
\centering
\caption{Scenarios: scheduling and RoHC combinations}
\label{tab:cases}
\begin{tabular}{lcccc}
\toprule
Scheduling & \multicolumn{2}{c}{Dynamic} & \multicolumn{2}{c}{SPS} \\
\cmidrule(lr){2-3}\cmidrule(lr){4-5}
RoHC & constant & variable & constant & variable \\
\midrule
Scenario & A & B & C & D \\
\bottomrule
\end{tabular}
\end{table}

\subsection{Quality criterion and capacity}\label{sec:criterion}
5QI~1 allows a packet delay budget (PDB) of 100~ms, which 98\% of packets must meet, and a packet error rate of $10^{-2}$~\cite{ts23501}. We measure each direction of each call over the pass: a direction is satisfied if at most 2\% of its delivered packets arrive later than 100~ms and at most 1\% are lost or discarded (the gNB and the UE discard a packet that has waited 100~ms in their buffer), and a call is satisfied if both directions meet the criteria. The \emph{capacity} is the number of simultaneous calls at which 95\% of calls are satisfied. Each point is the mean of 5 runs with independent UE positions and voice activity; UE~$i$ has the same position and traffic in every scenario, therefore the comparisons are paired.

\subsection{Simulator}
The simulator is built on ns-3-NTN~\cite{ns3ntn}, which combines 5G-LENA~\cite{patriciello2019} with the TR~38.811 NTN channel~\cite{sandri2023}. As recommended by 5G-LENA v5.1~\cite{lena51}, we applied the ns-3.49 spectrum channel fixes and performance patches to the ns-3.48 base. Our main additions:
\begin{itemize}
\item \textit{PDCCH (control channel):} Every grant or assignment reaches the UE as a DCI on the PDCCH, so the PDCCH may limit how many UEs the gNB can serve in each slot. We model it in four steps:

\emph{a) Room:} The control region (CORESET) spans 24 of the 25 RBs and takes 1, 2 or 3 symbols as the slot needs, i.e.\ 4, 8 or 12 control-channel elements (CCEs). A DCI occupies 1, 2, 4 or 8 CCEs (its aggregation level), placed where the UE looks for it, as given by the search-space hashing of TS~38.213~\cite{ts38213}. If none of the UE's positions is free or there is no data resource available, the DCI waits for a later slot. This is called blocking.

\emph{b) SINR:} In every slot with a control region, the UE measures the SINR over the CORESET's RBs, including path loss, shadowing, fast fading, noise and if applicable, interference from other beams. Every 10~ms it reports this value to the gNB, rounded to 0.5~dB, as an L1-SINR report~\cite{ts38214}.

\emph{c) Aggregation level:} For each DCI, the gNB takes the UE's last report and chooses the lowest aggregation level whose error rate at that SINR is at most 1\,\%. The error rates come from a link-level table for a 37-bit DCI with a 24-bit CRC (formats 0\_0 and 1\_0 \cite{ts38212}), computed for an AWGN channel with two receive antennas.  In our model, a UE needs at least 3.6, 0.6, $-2.4$ and $-5.4$~dB of SINR for level 1, 2, 4 and 8 respectively.

\emph{d) Decoding:} When the DCI arrives, the UE decodes it or misses it at random, with the table's error rate at its \emph{current} SINR. Because the SINR may have changed since the last report, a DCI can be missed even though the gNB aimed at 1\,\%. A missed DCI means a lost grant or assignment and wastes the PDSCH or PUSCH resources it allocated.

\item \textit{RoHC:} Header compression is modelled at the level of header sizes rather than by compressing actual headers. For the variable RoHC scheme, each packet is assigned the header that an RFC~3095 compressor would send in its position in the call, with the sizes of Fig.~\ref{fig:pkttypes}. IR packets are sent at call setup and after a radio link failure; once the decompressor has decoded one, it enters the steady state. Four context updates are sent at the start of each talk spurt and at the first SID update. The decompressor can withstand 13 consecutive lost packets with the next UO-0 header and up to 61 with the next context update. After longer bursts it requests repair: a NACK, answered by a context update, or, after more than 61, a STATIC-NACK, answered by an IR packet. For the constant scheme, all headers are 3~bytes, even for initialization or context update.

\item \textit{SPS/CG:} downlink SPS and uplink Type~2 configured grants of TS~38.321~\cite{ts38321}, with the schemes above. The uplink block is one RB over all data symbols of each slot, with $K$ and MCS chosen as below. The downlink block uses mapping type~A on 2~RBs. Retransmissions are scheduled by DCI.

\item \textit{PUSCH repetition:} Since the uplink is limited, we need a complementary technique to increase reliability. In this work we used PUSCH repetition, based on repetition type~A of TS~38.214~\cite{ts38214}: a transport block is sent in $K$ consecutive slots on the same RB, without further DCI, and the gNB combines the $K$ receptions before decoding. The redundancy versions cycle as 0, 2, 3, 1. $K$ is taken from the Rel-17 set \{1, 2, 3, 4, 7, 8, 12, 16, 20, 24, 28, 32\} and is indicated per grant through the time-domain allocation of the DCI. For each grant, the gNB takes the UE's last uplink SINR and chooses the smallest $K$ for which $K$ times that SINR reaches 2~dB, then the highest MCS that decodes at 10\% BLER after combining. If the resulting block cannot hold the packet, $K$ is raised to the next value.

\item\textit{Limitations:} In ns-3, certain characteristics of a real NR system are implemented in an ideal way: e.g., PUCCH is ideal and not charged with errors, therefore a HARQ message is never lost; the gNB accurately knows each link's SINR; and a repetition whose slot is taken is deferred to a later slot rather than dropped. Although we admit these shortcomings, all tested schemes undergo the same conditions, so the comparisons between them are fair.
\end{itemize}

\section{Results}\label{sec:results}
\begin{figure}[p]
\centering
\begin{subfigure}[t]{0.49\linewidth}\centering
  \includegraphics[width=\linewidth]{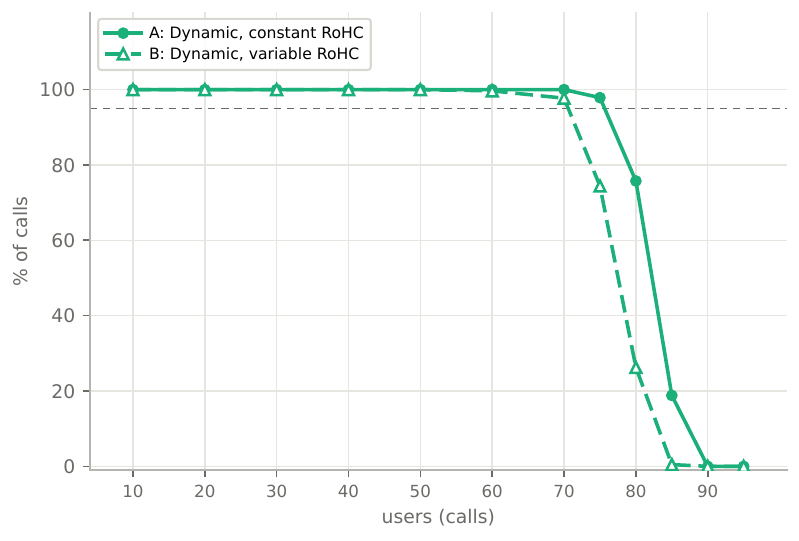}
  \caption{Satisfied calls, AMR-NB (20~ms)}\label{fig:dyn_sat20}
\end{subfigure}\hfill
\begin{subfigure}[t]{0.49\linewidth}\centering
  \includegraphics[width=\linewidth]{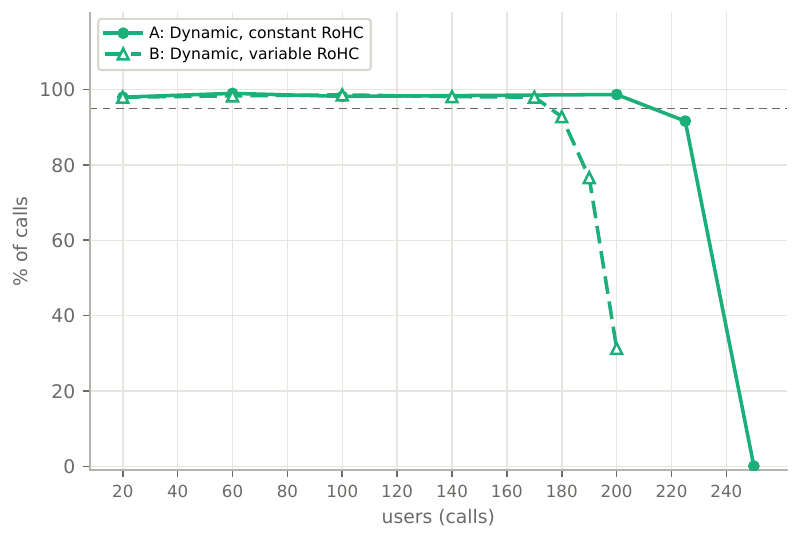}
  \caption{Satisfied calls, ULBC (80~ms)}\label{fig:dyn_sat80}
\end{subfigure}

\vspace{1mm}
\begin{subfigure}[t]{0.49\linewidth}\centering
  \includegraphics[width=\linewidth]{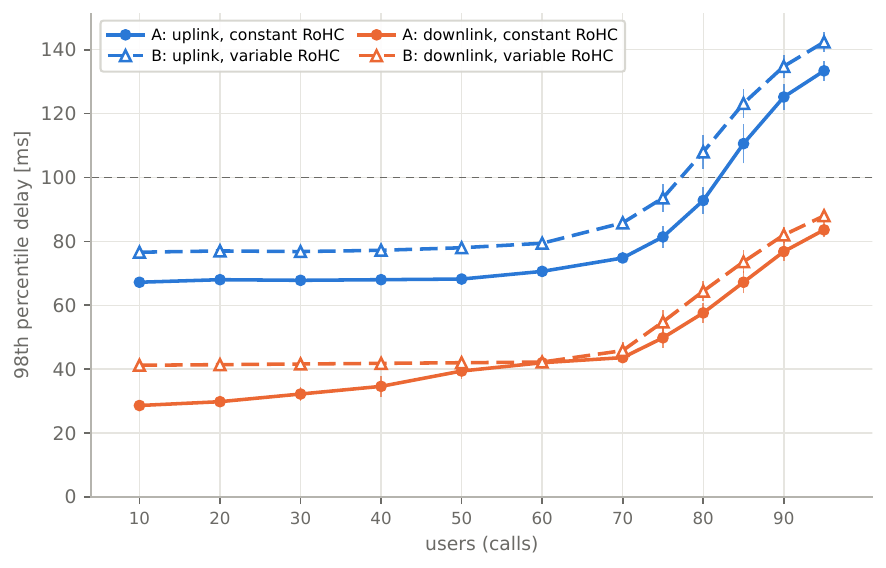}
  \caption{98th-percentile delay, AMR-NB (20~ms)}\label{fig:dyn_delay20}
\end{subfigure}\hfill
\begin{subfigure}[t]{0.49\linewidth}\centering
  \includegraphics[width=\linewidth]{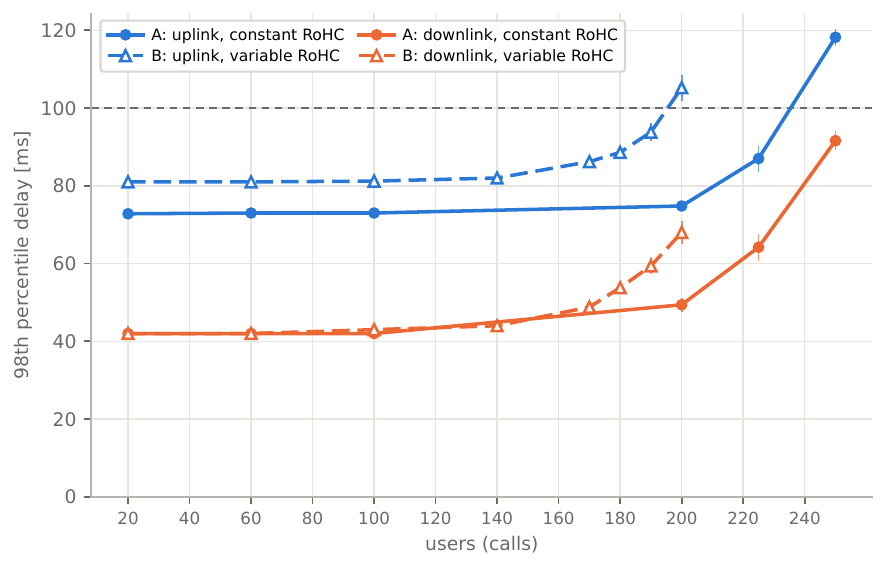}
  \caption{98th-percentile delay, ULBC (80~ms)}\label{fig:dyn_delay80}
\end{subfigure}

\vspace{1mm}
\begin{subfigure}[t]{0.49\linewidth}\centering
  \includegraphics[width=\linewidth]{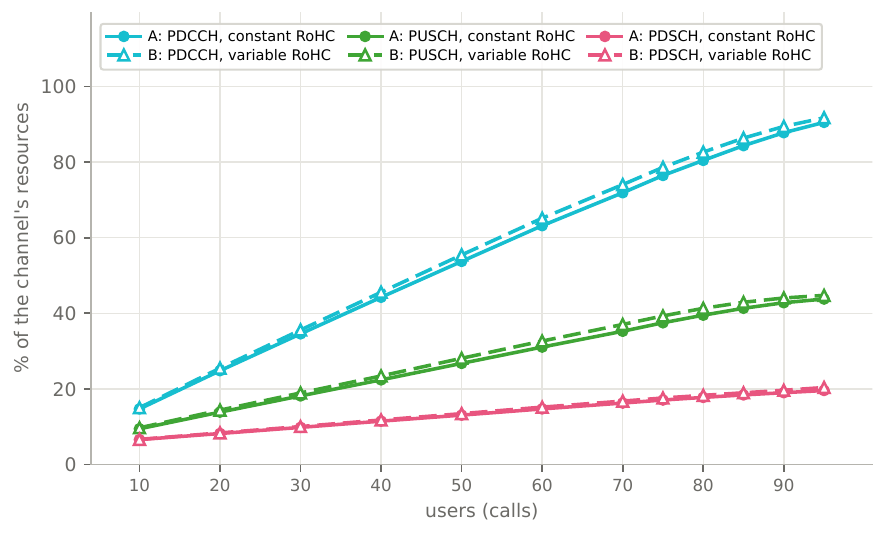}
  \caption{Utilisation, AMR-NB (20~ms)}\label{fig:dyn_util20}
\end{subfigure}\hfill
\begin{subfigure}[t]{0.49\linewidth}\centering
  \includegraphics[width=\linewidth]{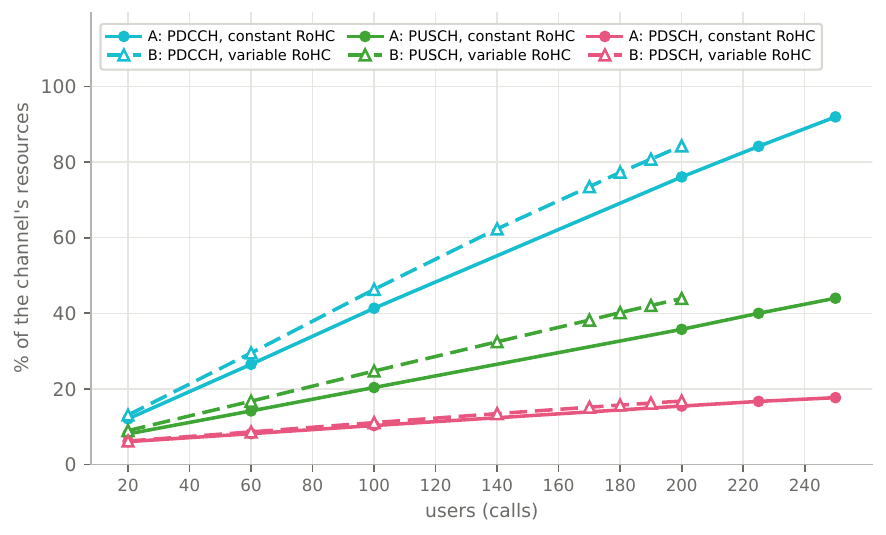}
  \caption{Utilisation, ULBC (80~ms)}\label{fig:dyn_util80}
\end{subfigure}
\caption{Dynamic scheduling (A: constant RoHC, B: variable RoHC) against the number of calls, with AMR-NB (20~ms) on the left and ULBC (80~ms) on the right: (a), (b) satisfied calls, dashed line at 95\%; (c), (d) uplink and downlink 98th-percentile delay, dashed line at the 100-ms PDB; (e), (f) PDCCH, PUSCH and PDSCH utilisation.}
\label{fig:dynamic}
\end{figure}

\begin{figure}[p]
\centering
\begin{subfigure}[t]{0.49\linewidth}\centering
  \includegraphics[width=\linewidth]{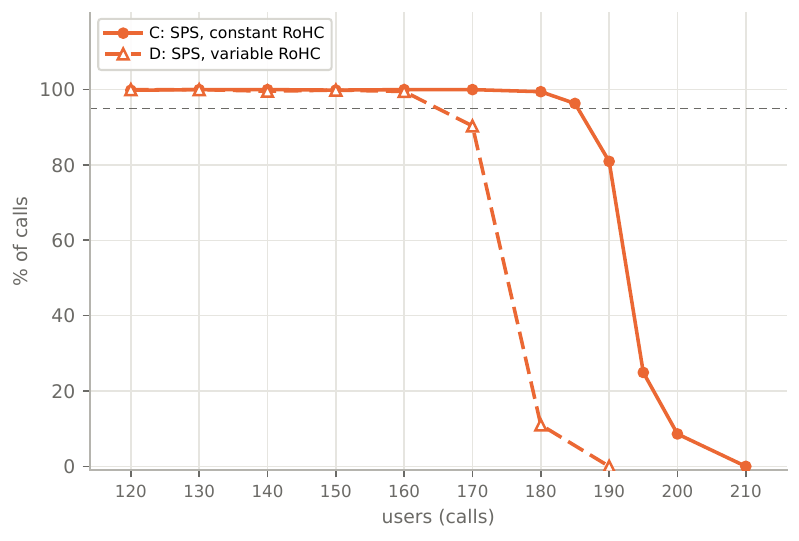}
  \caption{Satisfied calls, AMR-NB (20~ms)}\label{fig:sps_sat20}
\end{subfigure}\hfill
\begin{subfigure}[t]{0.49\linewidth}\centering
  \includegraphics[width=\linewidth]{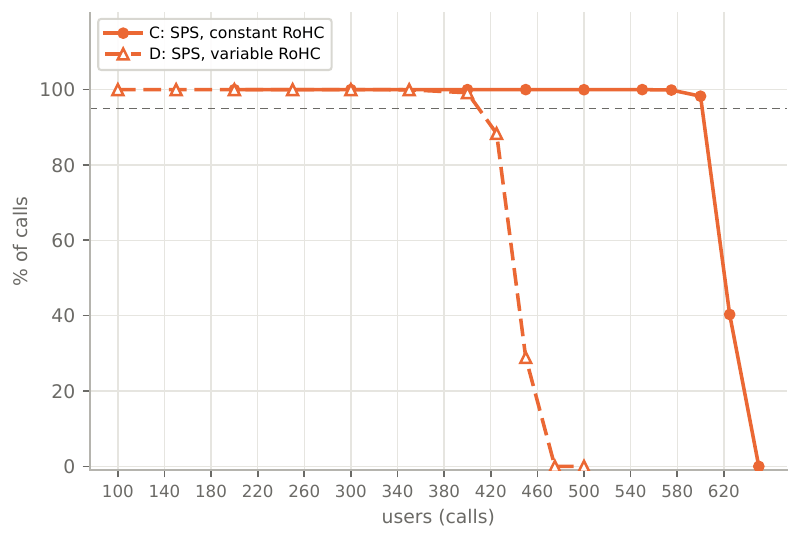}
  \caption{Satisfied calls, ULBC (80~ms)}\label{fig:sps_sat80}
\end{subfigure}

\vspace{1mm}
\begin{subfigure}[t]{0.49\linewidth}\centering
  \includegraphics[width=\linewidth]{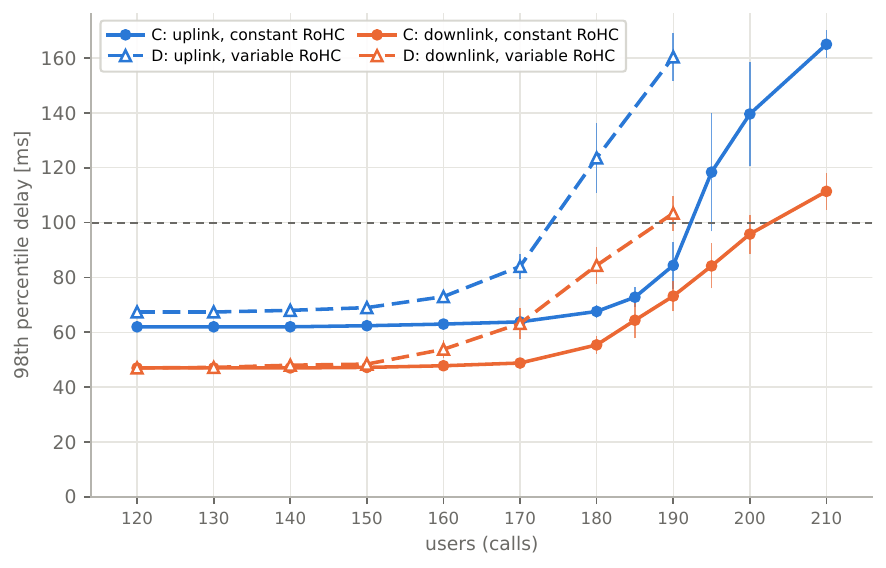}
  \caption{98th-percentile delay, AMR-NB (20~ms)}\label{fig:sps_delay20}
\end{subfigure}\hfill
\begin{subfigure}[t]{0.49\linewidth}\centering
  \includegraphics[width=\linewidth]{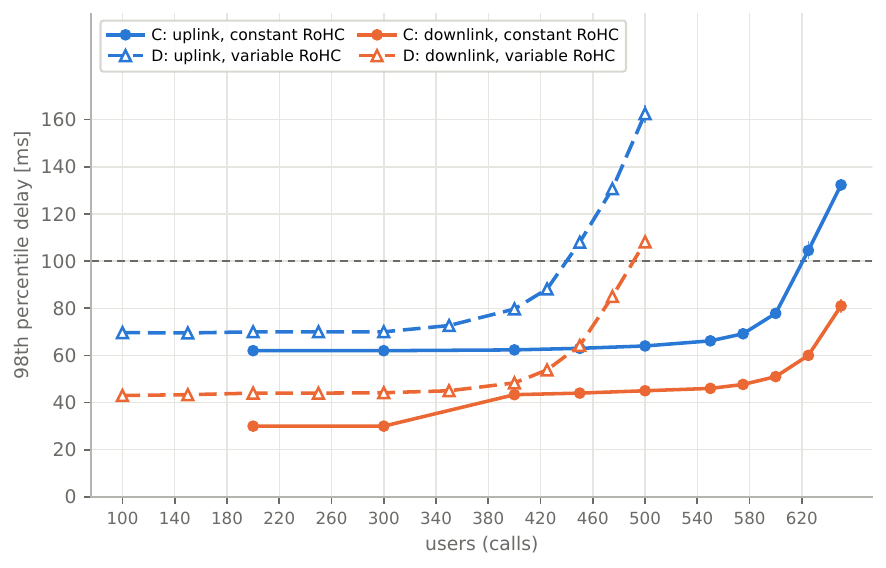}
  \caption{98th-percentile delay, ULBC (80~ms)}\label{fig:sps_delay80}
\end{subfigure}

\vspace{1mm}
\begin{subfigure}[t]{0.49\linewidth}\centering
  \includegraphics[width=\linewidth]{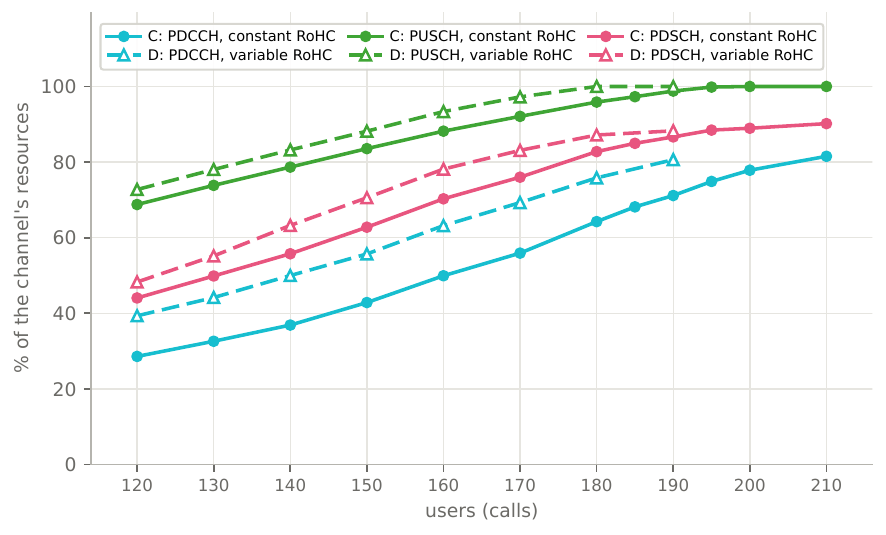}
  \caption{Utilisation, AMR-NB (20~ms)}\label{fig:sps_util20}
\end{subfigure}\hfill
\begin{subfigure}[t]{0.49\linewidth}\centering
  \includegraphics[width=\linewidth]{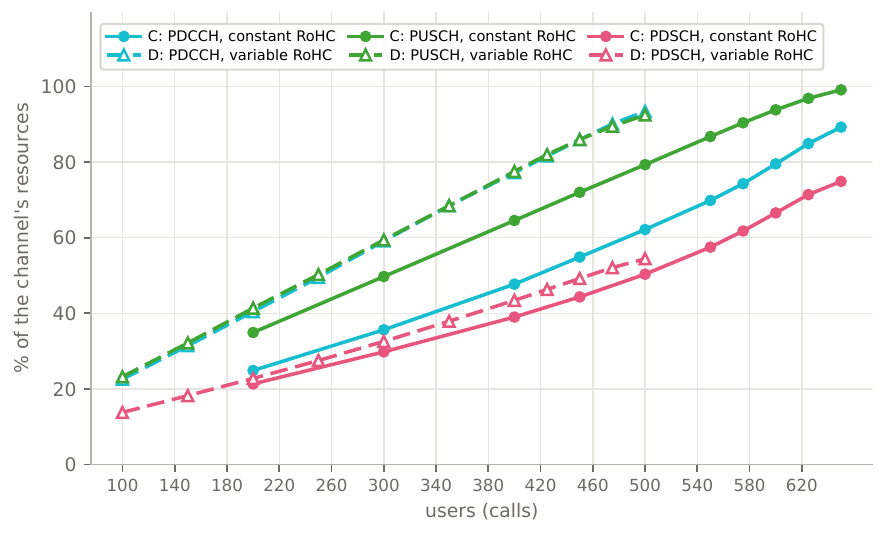}
  \caption{Utilisation, ULBC (80~ms)}\label{fig:sps_util80}
\end{subfigure}
\caption{SPS (C: constant RoHC, D: variable RoHC) against the number of calls, with AMR-NB (20~ms) on the left and ULBC (80~ms) on the right: (a), (b) satisfied calls, dashed line at 95\%; (c), (d) uplink and downlink 98th-percentile delay, dashed line at the 100-ms PDB; (e), (f) PDCCH, PUSCH and PDSCH utilisation. In (f), the PDCCH and PUSCH curves of D coincide.}
\label{fig:sps}
\end{figure}

\subsection{Capacity}
Figs.~\ref{fig:dynamic}(a,b) and~\ref{fig:sps}(a,b) show the share of satisfied calls and Table~\ref{tab:capacity} the capacity of each scenario. With AMR-NB, dynamic scheduling carries 75.6 (A) and 70.6 (B) calls per beam, and SPS carries 185.4 (C) and 164.9 (D). With ULBC, the capacity is 213.1 (A) and 175.7 (B) calls with dynamic scheduling and 601.4 (C) and 409.6 (D) with SPS.

Compared to dynamic scheduling, SPS increases the capacity by 145.2\% with constant RoHC and 133.6\% with variable RoHC for AMR-NB, and by 182.2\% and 133.1\% for ULBC.

Constant RoHC carries 7.1\% and 12.4\% more calls than variable RoHC with dynamic scheduling and SPS, respectively, for AMR-NB, and 21.3\% and 46.8\% more for ULBC. Compared to dynamic scheduling with variable RoHC, SPS with constant RoHC increases the capacity by 162.6\% for AMR-NB and 242.3\% for ULBC.

\begin{table}[!h]
\caption{Capacity of one 5-MHz beam (calls at 95\% satisfied)}\label{tab:capacity}
\centering
\begin{tabular}{@{}llcc@{}}
\toprule
Scenario & Scheduling, RoHC & AMR-NB, 20~ms & ULBC, 80~ms \\
\midrule
A & dynamic, constant & 75.6  & 213.1 \\
B & dynamic, variable & 70.6  & 175.7 \\
C & SPS, constant   & 185.4 & 601.4 \\
D & SPS, variable   & 164.9 & 409.6 \\
\bottomrule
\end{tabular}
\end{table}

\begin{table}[!h]
\caption{Channel utilisation at the capacity (\%)}\label{tab:util}
\centering
\begin{tabular}{@{}lccccccc@{}}
\toprule
& \multicolumn{3}{c}{AMR-NB, 20~ms} & & \multicolumn{3}{c}{ULBC, 80~ms} \\
\cmidrule(lr){2-4}\cmidrule(lr){6-8}
Scenario & PDCCH & PUSCH & PDSCH & & PDCCH & PUSCH & PDSCH \\
\midrule
A, dynamic, constant & 77.0 & 37.8 & 17.2 & & 80.3 & 38.0 & 16.1 \\
B, dynamic, variable & 74.6 & 37.3 & 16.9 & & 75.7 & 39.4 & 15.5 \\
C, SPS, constant     & 68.4 & 97.4 & 85.1 & & 79.8 & 94.0 & 66.8 \\
D, SPS, variable     & 66.2 & 95.3 & 80.6 & & 78.9 & 79.2 & 44.5 \\
\bottomrule
\end{tabular}
\end{table}

\subsection{Analysis}
\textit{Dynamic scheduling is limited by the PDCCH.} Each call needs about 33--36 uplink and 30 downlink DCIs per second. At the capacity of A (75.6 calls), 77.0\% of the CCEs are in use on average, while the PUSCH is only 37.8\% and the PDSCH 17.2\% used (Table~\ref{tab:util}, Figs.~\ref{fig:dynamic}(e,f) and~\ref{fig:sps}(e,f)). Therefore, the data channels have room, but the grants cannot be delivered. The uplink fails first, as its delay rises sharply beyond the capacity. Even apart from its weaker link budget, the uplink has a longer delay than the downlink, because a packet that arrives in an empty buffer waits for a scheduling request and a grant, i.e., an extra round trip (Figs.~\ref{fig:dynamic}(c,d) and~\ref{fig:sps}(c,d)).

\textit{SPS shifts the limit to the uplink data channel.} SPS removes the per-packet DCIs, and the PUSCH becomes the most used resource. At the capacity of C, 97.4\% of the PUSCH, 85.1\% of the PDSCH and 68.4\% of the CCEs are used with AMR-NB, against 37.8\%, 17.2\% and 77.0\% at the capacity of A. With ULBC, C uses 94.0\% of the PUSCH, 66.8\% of the PDSCH and 79.8\% of the CCEs. The PDCCH load of SPS comes from the release and activation DCIs at every switch between the talk and silence configurations, and from the extra grants for packets that do not fit the configured block.

\textit{Constant RoHC headers save PDCCH resources.} With a constant 3-byte header, most packets fit the 22-byte configured block and are served in their occasion without a further DCI. With variable headers, the 13-byte context updates at the start of a talk spurt and at the first SID update make the packet larger than the block, and the rest needs an extra grant with its own DCI, which offsets part of the gain of SPS. In the uplink, such a grant also waits for a buffer status report or a scheduling request. Constant RoHC therefore carries 12.4\% more calls than variable RoHC with SPS for AMR-NB, and 46.8\% more for ULBC.

\FloatBarrier
\section{Conclusion}\label{sec:conclusion}
We evaluated the voice capacity of a LEO NR-NTN beam serving handheld UEs with an ns-3 model that includes a DCI-level PDCCH, RoHC, SPS/configured grants and PUSCH repetition. With RoHC and AMR-NB, dynamic scheduling is limited by the PDCCH at about 75 calls per 5-MHz beam. SPS removes most of the per-packet DCIs and shifts the limit to the data channel, especially to PUSCH, raising the capacity to 185 calls. A constant 3-byte RoHC header outperformed the variable headers of RFC~3095 by 7--12\%, because every packet that does not fit the configured block costs an extra grant. With an 80-ms ULBC codec the capacity grows to about 213 calls with dynamic scheduling and 600 calls with SPS, and the gain of a constant RoHC header rises to 21\% and 47\%, respectively, as a larger share of the packets carries a context update. Future work covers multi-beam and multi-satellite deployments, beam and satellite handover, and admission control.
\FloatBarrier
\section*{Acknowledgment}
This work was supported by Qualcomm Inc. The authors thank the Qualcomm team for their technical discussions and feedback on this work.


\end{document}